%% file: main.tex
\documentclass[twocolumn,floatfix,letterpaper,aps,pra,10pt,amsmath,amssymb]{revtex4-1}

\usepackage{amsfonts}
\usepackage{amsmath}
\usepackage{bm}
\usepackage{setspace}
\usepackage{graphicx}
\usepackage{color,xcolor}
\usepackage{multirow}
\usepackage{verbatim}
\usepackage{booktabs}
\usepackage{threeparttable}
\usepackage{hyperref}
\usepackage[normalem]{ulem}

\hypersetup{colorlinks=true,linkcolor=blue,citecolor=blue,urlcolor=blue}

\newcommand{\bra}[1]{\langle #1 |}
\newcommand{\ket}[1]{| #1 \rangle}
\newcommand{\abs}[1]{|#1|}

\newcommand{\bo}[1]{\boldsymbol{#1}}
\newcommand{\br}{\boldsymbol{r}}

\newcommand{\bk}{\bo{k}}

\newcommand{\rme}{\mathrm{e}}

\newcommand{\rmd}{\mathrm{d}}
\newcommand{\rmi}{\mathrm{i}}

\begin{document}
\title{Nearly Tight Lieb--Oxford Bound on the Exchange Energy}
\author{Ye Li}
\email{pkupkupku@pku.edu.cn}
\affiliation{College of Chemistry and Molecular Engineering, Peking University, Beijing 100871, China}
\date{December 12, 2026}
\begin{abstract}
Exact constraints play an important role in the development of density functional approximations. A special constraint is the Lieb--Oxford bound on the exchange energy,
$E_{\rm x}[\rho] \geq -C\int \rho^{4/3}(\br)\rmd\br$,
with a \textit{conjectured} optimal constant $C_1\approx 1.091817$.
This conjectured constraint was applied in the construction of the successful strongly constrained and appropriately normed (SCAN) functional, although the best rigorous bound available at the time had a much larger constant $C=1.6358$, inherited from the corresponding bound on the exchange-correlation energy.
Subsequent work reduced the constant specific to exchange energy to $C=1.2490$ [\textit{Lett. Math. Phys.} \textbf{112}, 92 (2022)] and, more recently, to $C=1.2097$ [\textit{Phys. Rev. A} \textbf{114}, 062811 (2026)], leaving a substantial gap to the conjectured value.
By extending the technique from the latter work into a form more suitable for exchange energy, here we prove that $E_{\rm x}[\rho] \geq -(C_1 + \delta)\int \rho^{4/3}(\br)\rmd\br$ with $\delta = 2.3\times 10^{-5}$, which is very close to the conjectured value. 
We further establish the conjectured bound for all two-electron systems, extending the previously known result that this bound holds for one-electron systems.
These results provide strong support for the conjectured Lieb--Oxford bound on exchange energy and strengthen the mathematical foundation for its use in developing density functional approximations.	
\end{abstract}
\maketitle

\section{Introduction}
\label{sec:introduction}

Density functional theory (DFT)\cite{Hohenberg1964B864,Kohn1965A1133} is an essential tool for electronic structure calculations in physics, chemistry, and materials science.\cite{Jones2015897,Cohen2012289,Becke201418A301,Teale202228700} Its practical accuracy depends on density functional approximations (DFAs) for the exchange-correlation energy. Exact constraints on this energy provide important guidance for DFA development,\cite{Perdew20011,Burke2012150901,Kaplan2023193} as demonstrated by the success of many constraint-guided DFAs, including the Perdew--Burke--Ernzerhof (PBE)\cite{perdew19963865}, Tao--Perdew--Staroverov--Scuseria (TPSS)\cite{Tao2003146401}, and strongly constrained and appropriately normed (SCAN)\cite{Sun2015036402} functionals. Exact constraints have also been incorporated into machine-learned functionals.\cite{Kirkpatrick20211385,Dick2021L161109,Nagai2022013106,Pokharel2022174106,Luise2025250614665}

Among the 17 constraints used to construct SCAN, the strongly tightened Lieb--Oxford bound on exchange energy deserves particular attention because it is a conjectured constraint.\cite{Perdew2024010402} In the convention allowing arbitrary spin polarizations, this conjecture reads
\begin{equation}
    E_{\rm x}[\rho]\geq-C_1\int\rho^{4/3}(\br)\rmd\br,
    \qquad C_1\simeq1.091817,
\label{eq:intro_conjectured_exchange}
\end{equation}
where $C_1$ is the optimal constant for a one-electron density.\cite{Gadre19801034,Lieb1981427} The one-electron result also establishes, through spin scaling, the corresponding tight bound for a doubly occupied spatial orbital. However, extending this result to arbitrary electron numbers requires an additional argument. Perdew, Ruzsinszky, Sun, and Burke conjectured that the same constant applies for general exchange energies,\cite{Perdew201418A533} but a proof has remained unavailable.\cite{Perdew2022165}

Despite its conjectural status, this bound has already guided the construction of successful DFAs. Before SCAN, Sun, Perdew, and Ruzsinszky incorporated it into the meta-GGA made very simple (MVS) functional.\cite{Sun2015685} SCAN subsequently adopted the same constraint, enforcing the rounded local bound $F_{\rm x}\leq1.174$ on its exchange enhancement factor for spin-unpolarized densities.\cite{Sun2015036402} The strongly tightened exchange constraint is also used in more recent functionals, including r$^2$SCAN\cite{Furness20208208} and Lebeda–Aschebrock–Kümmel (LAK).\cite{Lebeda2024136402} These applications make it important to establish how closely a rigorous bound can approach the conjectured value.

When the conjectured bound was first used in functional construction, no tighter universal bound specific to exchange energy had been established. The best available rigorous constant was $1.6358$,\cite{Chan19993075} inherited from the general Lieb--Oxford bound on the indirect Coulomb energy, which also bounds the exchange-correlation energy.\cite{Lieb1979444,Lieb1981427,Perdew2022165} A substantially tighter exchange bound was obtained in 2022 by Lewin, Lieb, and Seiringer (LLS), who used the negative pair correlation of a Slater determinant to reduce the constant to $1.2490$.\cite{Lewin202292} Our previous work introduced Coulomb correction terms and further reduced it to $1.2097$.\cite{Li2026Improvement} However, that construction has an intrinsic limiting constant of approximately $1.2090$, so increasing the number of correction terms cannot close the remaining gap to $C_1$.

In this work, we develop a correction that retains more of the structure of the one-body density matrix and prove the nearly tight bound
\begin{equation}
    E_{\rm x}[\rho]\geq-(C_1+\delta)\int\rho^{4/3}(\br)\rmd\br,
\label{eq:intro_nearly_tight_exchange}
\end{equation}
where $\delta=2.3\times10^{-5}$. The constants $C_1+\delta$ and $C_1$ can thus be considered essentially the same for developing DFAs. We further give an analytical proof of the conjectured bound for all two-electron determinants, including the spin-polarized case. Together, these results substantially narrow the unresolved range of the optimal exchange constant and strengthen the mathematical basis for the conjectured constraint used in DFA development.

This paper is organized as follows. Section~\ref{sec:theory} reviews the exchange bound and the previous proofs, including their limitation. Section~\ref{sec:nearly-sharp-bound} presents the new construction, its optimization and verification, and the resulting bound. Section~\ref{sec:sharp-bound-two-orbital} proves the tight bound for the two-electron case.

\section{Theoretical Background}
\label{sec:theory}

Atomic units are used throughout. For convenience, we write $Q_\rho=\int\rho^{4/3}(\br)\rmd\br$ in the following text and suppress all spin indexes.

\subsection{Lieb--Oxford bound on the exchange energy}

In density functional theory, the exchange energy of a given density is defined as the exchange energy of its corresponding Kohn--Sham determinant $\Phi_{\rm KS}$,
\begin{equation}
	E_{\rm x}[\rho] 
	=
	E_{\rm x}[\Phi_{\rm KS}]
	=
	\bra{\Phi_{\rm KS}[\rho]}\hat{V}_{\rm ee}\ket{\Phi_{\rm KS}[\rho]} - E_{\rm H}[\rho],
\label{eq:exchange_def}
\end{equation} 
where $\hat{V}_{\rm ee}$ is the electron-electron Coulomb interaction, and $E_{\rm H}$ is the classical Hartree energy, 
\begin{equation}
	E_{\rm H}[\rho]
	= \dfrac{1}{2}\int\int
	\dfrac{\rho(\br)\rho(\br')}{\abs{\br-\br'}}\rmd\br\rmd\br'.
	\label{eq:Hartree_def}
\end{equation}

Originally, the Lieb--Oxford inequality bounds the indirect Coulomb energy of an arbitrary normalized many-electron state $\Psi$,\cite{Lieb1979444,Lieb1981427}
\begin{equation}
	E_{\rm ind}[\Psi]
	=\bra{\Psi}\hat{V}_{\rm ee}\ket{\Psi}-E_{\rm H}[\rho] \geq-C_{\rm LO}Q_\rho.
\label{eq:indirect_bound}
\end{equation}
The tightness of the general bound has also been investigated through the low-density limit,\cite{Levy199311638} strictly correlated electron states,\cite{Rasanen2011195111,Seidl20161076} and their optimal-transport formulation.\cite{Seidl2022345} Gradient-dependent refinements have been derived and examined for their implications for DFA construction.\cite{Lewin2015022507,Feinblum2014241105}
Since the indirect Coulomb energy of a Slater determinant equals its exchange energy, every indirect Coulomb energy bound also gives an exchange bound,
\begin{equation}
	E_{\rm x}[\rho]
	=
	E_{\rm x}[\Phi_{\rm KS}]
	=
	E_{\rm ind}[\Phi_{\rm KS}] \geq -C_{\rm LO}Q_\rho.
\end{equation}

However, the Lieb--Oxford constant $C_{\rm LO}$, which holds for indirect Coulomb energies of arbitrary states, might be less tight for a Lieb--Oxford bound on exchange energies. Now we denote by $C_*$ the smallest constant for which
\begin{equation}
	E_{\rm x}[\Phi]\geq-C_*Q_\rho
\label{eq:exchange_bound_target}
\end{equation}
holds for all Slater determinants, allowing arbitrary electron numbers and spin polarizations. This statement is stronger than a bound on $E_{\rm x}[\rho]$, as there is no requirement that the determinants are ground states of some Kohn--Sham systems. Therefore, Eq.\eqref{eq:exchange_bound_target} immediately implies
\begin{equation}
	E_{\rm x}[\rho]\geq-C_*Q_\rho.
	\label{eq:exchange_bound_target_rho}
\end{equation}  
For spin-unpolarized densities, using the spin-scaling property of exchange energy,\cite{Oliver1979397} we have
\begin{equation}
	E_{\rm x}[\rho]
	\geq
	-2^{-1/3}C_{*} Q_\rho.
\label{eq:spin_unpolarized_bound}
\end{equation}

The one-electron case provides a natural candidate for $C_*$. Since a single electron has no electron-electron interaction, its exchange energy cancels its Hartree energy exactly. We write the optimal one-electron constant as
\begin{equation}
	C_1=\sup_{\rho\geq0,\,\int\rho=1}
	\dfrac{E_{\rm H}[\rho]}{Q_\rho}
	\simeq1.091817.
\label{eq:C1_def}
\end{equation}
The numerical value follows from the solution of the Lane--Emden equation.\cite{Lieb1981427,Lewin202292} A doubly occupied spatial orbital has $E_{\rm x}[\rho]=-2E_{\rm H}[\rho/2] \geq-2^{-1/3}C_1Q_\rho$, and
this establishes the tight bound for spin-unpolarized two-electron determinants. Its extension to arbitrary electron numbers was conjectured by Perdew, Ruzsinszky, Sun, and Burke,\cite{Perdew201418A533} and discussed further by Perdew and Sun.\cite{Perdew2022165} In the convention of Eqs.\eqref{eq:exchange_bound_target}-\eqref{eq:spin_unpolarized_bound}, the corresponding conjecture is $C_*=C_1$, while the one-electron case already requires $C_*\geq C_1$.

This conjectured exchange bound has proved useful as a constraint for DFA design. For a spin-unpolarized semilocal exchange functional written as $E_{\rm x}=-A_{\rm x}\int\rho^{4/3}F_{\rm x}\rmd\br$ with $A_{\rm x}=\tfrac{3}{4}(3/\pi)^{1/3}$, the local condition $F_{\rm x}\leq C/(2^{1/3}A_{\rm x})$ is sufficient to enforce the spin-scaled global bound. After an early attempt \cite{Sun2015685}, Sun, Ruzsinszky and Perdew used $F_{\rm x}\leq1.174$ in developing the very successful SCAN functional.\cite{Sun2015036402} This factor $1.174$ corresponds to $C\simeq1.0924$ in our convention, differing from $C_1\simeq 1.091817$ only because the enhancement factor limit was rounded upward. The same constraint is also used in some more recent functionals such as r$^2$SCAN and LAK.\cite{Furness20208208,Lebeda2024136402}

To approach the conjectured value $C_1 \simeq 1.091817$, a proof specific to exchange energy is required. It is known that the optimal constant for the general indirect energy satisfies $C_{\rm LO}\geq1.4442$, as follows from the low-density uniform electron gas and the body-centered-cubic Wigner-crystal trial energy.\cite{Cotar2019170707664,Lewin2019035127} Consequently, even an optimal exchange-correlation bound cannot yield $C_1$ by restriction alone. Lewin, Lieb, and Seiringer (LLS) obtained the first substantially smaller exchange bound, $C_*\leq1.2490$, by using the negative pair correlation of a Slater determinant.\cite{Lewin202292} Our previous work reduced this upper bound to $1.2097$ by adding Coulomb correction terms.\cite{Li2026Improvement} We will review these constructions below because they identify the step that the present method improves.

\subsection{Proofs of previously reported bounds}

Here we review the proof of $C_*\leq1.2490$ by LLS,\cite{Lewin202292} followed by the generalization used in our previous work to obtain $C_*\leq1.2097$.\cite{Li2026Improvement}

For a Slater determinant with orthonormal occupied orbitals $\{\psi_i\}$, the exchange energy is
\begin{equation}
	E_{\rm x}[\Phi]
	=
	- \dfrac{1}{2}\int\int \dfrac{\abs{\gamma_1(\br,\br')}^2}{\abs{\br-\br'}} \rmd\br\rmd\br',
	\label{eq:Ex_def}
\end{equation}
where $\gamma_1(\br,\br')=\sum_i\psi_i(\br)\psi_i^*(\br')$ is the one-body reduced density matrix and $\rho(\br)=\gamma_1(\br,\br)$. Two elementary properties will be used. First, the Cauchy--Schwarz inequality gives
\begin{equation}
\begin{aligned}
	\abs{\gamma_1(\br,\br')}^2
	&=\abs{\sum_i\psi_i(\br)\psi_i^*(\br')}^2 \\
	&\leq\Big[\sum_i\abs{\psi_i(\br)}^2\Big]
	\Big[\sum_i\abs{\psi_i(\br')}^2\Big] \\
	&=\rho(\br)\rho(\br').
\end{aligned}
\label{eq:Det_prop}
\end{equation}
Second, for a general fermionic state, the Pauli restriction on occupation numbers $0\leq n_i\leq1$ implies
\begin{equation}
	\begin{aligned}
		\int\abs{\gamma_1(\br,\br')}^2\rmd\br'
		&=\sum_i n_i^2\abs{\psi_i(\br)}^2 \\
		&\leq\sum_i n_i\abs{\psi_i(\br)}^2=\rho(\br),
	\end{aligned}
\end{equation}
which gives
\begin{equation}
	\int\int\abs{\gamma_1(\br,\br')}^2 \rho^{1/3}(\br)\rmd\br\rmd\br'
	\leq
	Q_\rho.
	\label{eq:Fermi_prop}
\end{equation}
For a Slater determinant, the occupations are $n_i\in\{0,1\}$, so equality holds in Eq.\eqref{eq:Fermi_prop}. But only the inequality is needed for the proof.

Now for any $\lambda>0$, define
\begin{equation}
\begin{aligned}
	a_\lambda(\br,\br') &:= \lambda\abs{\br-\br'}\rho^{1/3}(\br),\\
	b_\lambda(\br,\br') &:= \lambda\abs{\br-\br'}\rho^{1/3}(\br'),
\end{aligned}
\label{eq:ab_def}
\end{equation}
so that Eq.\eqref{eq:Fermi_prop} gives
\begin{equation}
\begin{aligned}
	E_{\rm x}[\Phi]&\geq-\lambda Q_\rho
	-\dfrac{1}{2}\int\int
	\dfrac{\abs{\gamma_1(\br,\br')}^2(1-a_\lambda-b_\lambda)}{\abs{\br-\br'}}
	\rmd\br\rmd\br'.
\end{aligned}
\label{eq:Ex_decompose}
\end{equation}
We suppress the arguments of $a_\lambda$ and $b_\lambda$ when no confusion arises. Taking the positive part and then using Eq.\eqref{eq:Det_prop} yields
\begin{equation}
\begin{aligned}
	\abs{\gamma_1(\br,\br')}^2(1-a_\lambda-b_\lambda)
	&\leq\abs{\gamma_1(\br,\br')}^2(1-a_\lambda-b_\lambda)_+ \\
	&\leq\rho(\br)\rho(\br')(1-a_\lambda-b_\lambda)_+.
\end{aligned}
\label{eq:residual_estimate}
\end{equation}
Here $(g)_+=\max(g,0)$. Thus,
\begin{equation}
\begin{aligned}
	E_{\rm x}[\Phi]&\geq-\lambda Q_\rho -\dfrac{1}{2\lambda^6}\int\int
	\dfrac{\Theta_+(a_\lambda,b_\lambda)}{\abs{\br-\br'}^7}\rmd\br\rmd\br',
\end{aligned}
\label{eq:Ex_geq_Theta}
\end{equation}
where
\begin{equation}
	\Theta_+(x,y) = x^3 y^3 (1-x-y)_+.
\label{eq:Theta_def}
\end{equation}

Then comes an important observation that for any single-variable function $f(x)$,
\begin{equation}
\begin{aligned}
	\dfrac{1}{2\lambda^6}\int\int
	\dfrac{f(a_\lambda)+f(b_\lambda)}{\abs{\br-\br'}^7}\rmd\br\rmd\br'
	=\dfrac{J[f]}{\lambda^2}Q_\rho,
\end{aligned}
\label{eq:f_integral}
\end{equation}
where
\begin{equation}
	J[f] = 4\pi\int_{0}^{+\infty}f(x)x^{-5}\rmd x.
\label{eq:J_def}
\end{equation}
The detailed derivation can be found in Ref.\cite{Lewin202292} and is also given in the Supplemental Material \cite{SupplementalMaterial}. Therefore, any control function $f$ satisfying the control inequality
\begin{equation}
	\Theta_+(x,y) \leq f(x) + f(y),\qquad \forall x,y\geq0,
\label{eq:control_inequality_lls}
\end{equation}
provides the estimate
\begin{equation}
	E_{\rm x}[\Phi]
	\geq
	-\Big(\lambda + \dfrac{1}{\lambda^2}J[f]\Big)Q_\rho.
\end{equation}
This inequality holds for all $\lambda>0$. Choosing the optimal $\lambda=(2J[f])^{1/3}$ then gives
\begin{equation}
	E_{\rm x}[\Phi]
	\geq
	-\dfrac{3}{2}(2J[f])^{1/3} Q_\rho.
\label{eq:lls_exchange_bound}
\end{equation}
Therefore, one can minimize $J[f]$ under the constraint Eq.\eqref{eq:control_inequality_lls} to optimize the Lieb--Oxford bound on exchange energy. LLS constructed an admissible control function $f$ giving\cite{Lewin202292}
\begin{equation}
	E_{\rm x}[\Phi]
	\geq
	-1.2490\ Q_\rho.
\end{equation}
Numerically, they also found that $1.2490$ is the best value that can be obtained in their approach.

In our previous work,\cite{Li2026Improvement} the control inequality Eq.\eqref{eq:control_inequality_lls} was generalized to
\begin{equation}
	\Theta_+(x,y)+\sum_{\ell=1}^{L}B_{\sigma_\ell}(x,y)
	\leq
	f(x)+f(y),\quad \forall x,y\geq 0,
	\label{eq:previous_control}
\end{equation}
where
\begin{equation}
	B_\sigma(x,y)
	=
	x^3y^3\int\int
	\dfrac{\sigma(\br)\sigma(\br')}{\abs{\bo{e}+\br/x-\br'/y}}
	\rmd\br\rmd\br'.
	\label{eq:previous_channel}
\end{equation}
Here $\bo{e}$ is any unit vector, and each $\sigma_\ell$ is a spherically symmetric charge distribution satisfying $\int \sigma_\ell(\br)\rmd\br=0$. Spherical symmetry removes the dependence on the direction of $\bo{e}$. The essential property is \cite{Li2026Improvement}
\begin{equation}
	\dfrac{1}{2\lambda^6}\int\int
	\dfrac{B_\sigma(a_\lambda,b_\lambda)}{\abs{\br-\br'}^7}
	\rmd\br\rmd\br'
	\geq0.
\label{eq:previous_channel_positive}
\end{equation}
Combining Eqs.\eqref{eq:Ex_geq_Theta}, \eqref{eq:f_integral}, \eqref{eq:previous_control} and \eqref{eq:previous_channel_positive} therefore gives
\begin{equation}
	E_{\rm x}[\Phi]
	\geq
	-\dfrac{3}{2}(2J[f])^{1/3}Q_\rho,
	\label{eq:previous_exchange_bound}
\end{equation}
with $f$ satisfying the corrected inequality Eq.\eqref{eq:previous_control}. 

Although the integrated contribution of $B_\sigma$ is nonnegative, $B_\sigma$ itself can take negative values at some $(x,y)$
pairs. Therefore, a function $f$ violating Eq.\eqref{eq:control_inequality_lls} might
satisfy Eq.\eqref{eq:previous_control} after choosing some proper $\{\sigma_\ell\}$. This
enables us to minimize $J[f]$ on a larger domain and
obtain tighter bounds from Eq.\eqref{eq:previous_exchange_bound}. 

In the previous work, by using five correction terms in Eq.\eqref{eq:previous_control} and minimizing $J[f]$ with respect to $f$ and $\{\sigma_\ell\}$, the Lieb-Oxford bound on exchange energy
was improved to
\begin{equation}
	E_{\rm x}[\Phi]
	\geq
	-1.2097\ Q_\rho.
\end{equation}

\subsection{Intrinsic limitation of the previous approach}
\label{subsec:limit_previous_method}

The value $1.2097$ remains substantially above $C_1$. Moreover, increasing the number of correction terms cannot remove this gap.\cite{Li2026Improvement} On the diagonal $x=y$, Eq.\eqref{eq:previous_control} requires
\begin{equation}
	2f(x)\geq x^6(1-2x)_++\sum_{\ell=1}^{L}B_{\sigma_\ell}(x,x).
\label{eq:previous_diagonal}
\end{equation}
For every neutral radial distribution in this construction, Newton's shell theorem gives the cancellation \cite{Li2026Improvement}
\begin{equation}
	\int_0^{+\infty}B_\sigma(x,x)x^{-5}\rmd x=0.
\label{eq:previous_diagonal_cancellation}
\end{equation}
Multiplying Eq.\eqref{eq:previous_diagonal} by $2\pi x^{-5}$ and integrating therefore yields
\begin{equation}
	J[f]\geq2\pi\int_0^{1/2}x(1-2x)\rmd x=\dfrac{\pi}{12}.
\label{eq:previous_J_floor}
\end{equation}
Consequently, every constant produced by Eq.\eqref{eq:previous_exchange_bound} satisfies
\begin{equation}
	\dfrac{3}{2}(2J[f])^{1/3}
	\geq\dfrac{3}{2}\left(\dfrac{\pi}{6}\right)^{1/3}
	\simeq1.2090.
\label{eq:previous_constant_floor}
\end{equation}
The five-term result is already close to this limit. A substantial improvement therefore requires retaining more information before the density-matrix estimate in Eq.\eqref{eq:residual_estimate}.

\section{Nearly Tight Bound}
\label{sec:nearly-sharp-bound}

The correction used in the previous approach was originally developed for the exchange-correlation bound. For exchange energy, the structure of Slater determinants provides additional information. In this section, we introduce a correction whose integral is nonnegative when weighted by $\abs{\gamma_1(\br,\br')}^2$. This allows us to modify the residual term $1-a_\lambda-b_\lambda$ before taking its positive part and leads to a much tighter bound.

\subsection{Improved estimation}

Our key observation is that if there is a function $G(x,y)$ satisfying
\begin{equation}
	\int\int
	\dfrac{\abs{\gamma_1(\br,\br')}^2G(a_\lambda,b_\lambda)}{\abs{\br-\br'}}
	\rmd\br\rmd\br'
	\geq
	0
\label{eq:gram_positive}
\end{equation}
for every determinant and every $\lambda>0$, then adding $G$ to the residual $(1-a_\lambda-b_\lambda)$ in Eq.\eqref{eq:Ex_decompose} preserves a lower bound on the energy. Using the same estimates as in Eq.\eqref{eq:residual_estimate} also gives
\begin{equation}
\begin{aligned}
	\abs{\gamma_1(\br,\br')}^2
	[1-a_\lambda-b_\lambda+G(a_\lambda,b_\lambda)] \leq
	\dfrac{\Theta_{G,+}(a_\lambda,b_\lambda)}
	{\lambda^6\abs{\br-\br'}^6}.
\end{aligned}
\label{eq:gram_residual_estimate}
\end{equation}
where
\begin{equation}
	\Theta_{G,+}(x,y)
	=
	x^3y^3\big[1-x-y+G(x,y)\big]_+.
	\label{eq:gram_Theta}
\end{equation}
It therefore follows that
\begin{equation}
\begin{aligned}
	E_{\rm x}[\Phi]
	\geq
	-\lambda Q_\rho -\dfrac{1}{2\lambda^6}\int\int
	\dfrac{\Theta_{G,+}(a_\lambda,b_\lambda)}{\abs{\br-\br'}^7}
	\rmd\br\rmd\br'.
\end{aligned}
\label{eq:gram_energy}
\end{equation}
Now the appropriate control inequality becomes
\begin{equation}
	\Theta_{G,+}(x,y)
	\leq
	f(x)+f(y),
	\qquad \forall x,y\geq0.
	\label{eq:gram_control}
\end{equation}
Applying Eq.\eqref{eq:f_integral} and optimizing $\lambda$ again gives
\begin{equation}
	E_{\rm x}[\Phi]\geq-\dfrac{3}{2}(2J[f])^{1/3}Q_\rho.
\label{eq:gram_final_bound}
\end{equation}

Similar to the $B_\sigma(x,y)$ function used in our previous approach, $G(x,y)$ satisfying \eqref{eq:gram_positive} can take negative values at some $(x,y)$ pairs, making more control functions $f$ admissible and enabling us to obtain a better Lieb--Oxford bound. Notably, the diagonal argument in Sec.\ref{subsec:limit_previous_method} does not impose the same $1.2090$ limit on the present construction. These features make the current method look promising for a significant improvement.

The remaining task is to find a large family of $G(x,y)$
satisfying \eqref{eq:gram_positive}. In this work we consider the following form,
\begin{equation}
	G(x,y)
	=
	\sum_{\ell=1}^{L}w_\ell\int_0^{+\infty}
	k\sin k\,\eta_{\ell,x}(k)\eta_{\ell,y}(k)\rmd k,
	\label{eq:gram_G}
\end{equation}
where $w_\ell\geq0$ and the $\{\eta_{\ell,x}\}$ are real-valued functions. We can prove that, if each $\eta_{\ell,x}$ satisfies the following scaling relation
\begin{equation}
	\eta_{\ell,tx}(tk)
	=
	t^{-1}\eta_{\ell,x}(k),
	\qquad t>0.
	\label{eq:gram_eta_scaling}
\end{equation}
then
\begin{equation}
\begin{aligned}
	&\quad \int\int
	\dfrac{\abs{\gamma_1(\br,\br')}^2G(a_\lambda,b_\lambda)}{\abs{\br-\br'}}
	\rmd\br\rmd\br' \\
	&=
	\sum_{\ell,i,j}\dfrac{w_\ell}{4\pi}\int
	\Bigg|\int\psi_i(\br)\psi_j^*(\br)\eta_{\ell,s_\lambda(\br)}(\abs{\bk})
	\rme^{\rmi\bk\cdot\br}\rmd\br\Bigg|^2\rmd\bk \\
	&
	\geq 0,
\end{aligned}
\label{eq:gram_G_positive}
\end{equation}
where the subscript of $\eta_{\ell,s_\lambda(\br)}$ is $s_\lambda(\br) = \lambda\rho^{1/3}(\br)$. A detailed proof is shown in the Supplemental Material \cite{SupplementalMaterial}. Notably, the previous correction $B_\sigma$ is included in this general family, as $G(x,y)=B_\sigma(x,y)/(x^3y^3)$ has the required Fourier representation, which is also proved in the Supplemental Material \cite{SupplementalMaterial}. Therefore, our current construction is strictly more powerful than the previous one.

A simple way to enforce the scaling relation Eq.\eqref{eq:gram_eta_scaling} is to generate each $\eta_{\ell,x}$ from an $x$-independent function $\phi_\ell$,
\begin{equation}
	\eta_{\ell,x}(k)
	=
	\dfrac{1}{x}\phi_\ell\!\left(\dfrac{k}{x}\right).
	\label{eq:gram_eta}
\end{equation}
In this work, we use a basis expansion form of $\phi_\ell$,
\begin{equation}
	\phi_\ell(q)
	=
	\rme^{-q/\beta}\sum_{m=1}^{D}\dfrac{v_{\ell m}}{\beta^{m+1}}q^m,
	\label{eq:gram_profiles}
\end{equation}
with real coefficients $v_{\ell m}$ and $\beta>0$. The exponential factor makes all integrals convergent, and the absence of a constant term gives a continuous zero extension of $G(x,y)$ on the axes. The scale $\beta$ controls how contracted the basis functions are, and it does not matter in the complete basis set limit $D\to\infty$. For a finite basis, the choice of $\beta$ will affect the final bound we obtain.

Substituting Eqs.\eqref{eq:gram_eta}-\eqref{eq:gram_profiles} into Eq.\eqref{eq:gram_G} gives
\begin{equation}
	G(x,y)
	=
	\sum_{m,n=1}^{D}M_{mn}\Gamma_{mn}(x,y),
\label{eq:gram_G_matrix_form}
\end{equation}
where, with $p=m+n+2$,
\begin{equation}
	\Gamma_{mn}(x,y)
	=\dfrac{(p-1)!x^{n+1}y^{m+1}}{(x+y)^p} {\rm Im}\big[
	(1-\rmi\dfrac{\beta xy}{x+y})^{-p}\big],
\label{eq:gram_coefficient_Gamma}
\end{equation}
and
\begin{equation}
	M_{mn}
	=
	\sum_{\ell=1}^{L}w_\ell v_{\ell m}v_{\ell n}.
\label{eq:gram_coefficient_matrix}
\end{equation}
Since $w_\ell\geq 0$, $\bo{M}$ is a positive semidefinite $D\times D$ matrix. Conversely, every such matrix has a representation of the form Eq.\eqref{eq:gram_coefficient_matrix} with at most $D$ nonzero terms. Therefore, we can map every ($\beta$, $\bo{M}$) pair to a $G(x,y)$ satisfying Eq.\eqref{eq:gram_positive}, and by doing this we have set $L=D$ in Eq.\eqref{eq:gram_G}. 

\subsection{Optimization and verification}

For fixed $\beta$ and $D$, we jointly optimize the positive semidefinite matrix $\bo{M}$ and the control function $f$. For numerical
optimization, we discretize both $f$ and $G(x, y)$ on grids
and enforce the constraint on grid points. Since $f$ must be nonnegative, Eq.\eqref{eq:gram_control} is equivalent to the inequality with $[1-x-y+G]_+$ replaced by $1-x-y+G$. The grid constraints are therefore linear in the matrix entries and the values of $f$. Therefore, while the joint optimization is a semidefinite program, we can optimize the control function $f$ by linear programming for every fixed $\bo{M}$.

However, numerical optimization on a finite grid alone does not establish a rigorous bound. First, floating-point rounding errors can affect both the numerical objective and the checks of the constraints. Second, Eq.\eqref{eq:gram_control} must hold for all $x,y\geq0$, including points between grid nodes and outside the search interval, which is not fully verified in the numerical optimization. To address these
issues, for each candidate used for a reported bound, we perform a computer-assisted verification using rational arithmetic. This verification technique was developed in our previous work,\cite{Li2026Improvement} and more details are supplied in the Supplemental Material \cite{SupplementalMaterial}. 

\subsection{The final bound}

\begin{table}[!t]
    \caption{Improved upper bounds on $C_{*}$ for different matrix dimensions $D$ at $\beta=4$ and $6$. All values are rounded upward to six decimal places.}
    \label{tab:results}
    \centering
    \begin{tabular}{@{\hspace{1.2em}}r@{\hspace{3em}}c@{\hspace{3em}}c@{\hspace{1.2em}}}
    \hline
    $D$ & $\beta=4$ & $\beta=6$ \\
    \hline
    0 & $1.248989$ & $1.248989$ \\
    1 & $1.248989$ & $1.248989$ \\
    2 & $1.186410$ & $1.213191$ \\
    4 & $1.158514$ & $1.152856$ \\
    8 & $1.121730$ & $1.122354$ \\
    16 & $1.101709$ & $1.102083$ \\
    32 & $1.094661$ & $1.094394$ \\
    64 & $1.092570$ & $1.092395$ \\
    128 & $1.092021$ & $1.091960$ \\
    256 & $1.091885$ & $1.091862$ \\
    512 & $1.091850$ & $1.091840$ \\
    \hline
    \end{tabular}
\end{table}

Table~\ref{tab:results} summarizes the verified upper bounds obtained with $\beta=4$ and $6$. The case $D=0$ has no correction and reproduces the $C_*\leq 1.2490$ result by LLS.\cite{Lewin202292} The bound is unchanged at $D=1$, which is a consequence of our special choice of basis. In fact, the optimal correction at $D=1$ vanishes for every $\beta>0$. See the Supplemental Material for a detailed proof.

Already at $D=2$, the bound for $\beta=4$ improves to $1.186410$, below the intrinsic limit of the previous construction. Increasing $D$ further lowers the verified constant. Our smallest verified upper bound, $C_*\leq1.091840$, is obtained for $D=512$ and $\beta=6$. Thus, for every Slater determinant,
\begin{equation}
	E_{\rm x}[\Phi]
	\geq
	-1.091840\,Q_\rho
	\geq
	-(C_1+\delta)Q_\rho,
	\label{eq:main_nearly_sharp_bound}
\end{equation} 
where $\delta=2.3\times 10^{-5}$. The optimal constant therefore satisfies
\begin{equation}
    0\leq C_*-C_1<\delta.
\label{eq:Cstar_interval}
\end{equation}
Relative to the previous upper bound $1.2097$, the width of the known interval is reduced by approximately $99.98\%$. Now the corresponding  constraint on the enhancement factor for spin-unpolarized densities is approximately $F_{\rm x} \leq 1.1734$, already lower than the rounded value $1.174$ used in SCAN. 

The bound may be further tightened by increasing $D$ or optimizing $\beta$ at fixed $D$. However, since $\delta=2.3\times 10^{-5}$ is already negligible in practice, the main motivation for pursuing further improvements would be to rigorously establish that $C_*=C_1$. Unfortunately, we have been unable to prove that the bound obtained with the present method converges to $C_1$ as $D\to\infty$. We therefore restrict our calculations to $D\leq512$, as both optimization and verification are already computationally demanding at $D=512$.

\section{Tight Bound for the Two-electron Case}
\label{sec:sharp-bound-two-orbital}

Although our approach has almost closed the gap between $C_1$ and the upper bound on $C_*$, it is still unknown whether $C_1=C_*$ for all densities. Crisostomo et al. suggested searching for a counterexample among spin-unpolarized four-electron densities formed from two spatial orbitals.\cite{Crisostomo202342} Through spin scaling, this is equivalent to testing fully spin-polarized two-electron determinants. Here we prove that the $C_1$ constant also holds for all two-electron determinants. 

Since the spin-unpolarized two-electron case is already covered by the one-electron case, we only need to consider two electrons filled into two orthonormal spatial orbitals $\psi_1$ and $\psi_2$, with $\rho=\abs{\psi_1}^2+\abs{\psi_2}^2$ and $\int\rho=2$. We first introduce
\begin{equation}
\begin{aligned}
	d_1&=\abs{\psi_1}^2-\abs{\psi_2}^2,\\
	d_2&=2{\rm Re}(\psi_1^*\psi_2),\qquad
	d_3=2{\rm Im}(\psi_1^*\psi_2).
\end{aligned}
\label{eq:two_real_densities}
\end{equation}
Then
\begin{equation}
	\int d_i(\br)\rmd\br=0,
	\qquad \sum_{i=1}^{3}d_i(\br)^2=\rho(\br)^2,
\label{eq:two_density_identities}
\end{equation}
and by some algebra,
\begin{equation}
\begin{aligned}
	\abs{\gamma_1(\br,\br')}^2
	=\dfrac{1}{2}\Big[\rho(\br)\rho(\br')
	+\sum_{i=1}^{3}d_i(\br)d_i(\br')\Big].
\end{aligned}
\label{eq:two_exchange_identity}
\end{equation}
Thus the exchange energy of the two-orbital determinant can be decomposed to the sum of classical Hartree energies of several charge distributions,
\begin{equation}
	E_{\rm x}[\Phi]
	=-\dfrac{1}{2}\Big(E_{\rm H}[\rho]+\sum_{i=1}^{3}E_{\rm H}[d_i]\Big).
\label{eq:two_energy_components}
\end{equation}

Notably, Eqs.\eqref{eq:two_density_identities}--\eqref{eq:two_energy_components} also hold after replacing the three $d_i$ with any orthogonal linear combinations of them,
\begin{equation}
	g_i(\br) = \sum_{j=1}^{3} O_{ij} d_j(\br),
\end{equation}
where $O_{ij}$ forms a $3\times 3$ orthogonal matrix. Now let us consider the following integrals
\begin{equation}
	A_{ij} = \int\dfrac{g_i(\br)g_j(\br)}{\rho(\br)}\rmd\br,
\end{equation}
then $\bo{A}$ is a $3\times 3$ real-symmetric matrix with $\mathrm{Tr}(\bo{A})=2$, as $\sum_{i}g_i^2(\br) = \rho(\br)^2$. Importantly, we can take $g_i$ such that all three diagonal elements of $\bo{A}$ are equal, namely $A_{11}=A_{22}=A_{33}=2/3$. This is a consequence of the \textit{Fillmore theorem},\cite{Fillmore1969} which states that every trace-zero real-symmetric matrix is orthogonally similar to a matrix whose diagonal elements are all zero. Applying this theorem to $\bo{A}-2/3\bo{I}$ gives what we need.   

With the above choice of $g_i$, we construct six nonnegative densities,
\begin{equation}
	f_{i,\pm}(\br)
	=\dfrac{\rho(\br)}{4}
	\left(1\pm\sqrt{3}\dfrac{g_i(\br)}{\rho(\br)}\right)^2
	\geq 0.
\label{eq:two_auxiliary_densities}
\end{equation}
Using the identities $\int \rho = 2$, $\int g_i = 0$ and $\int g_i^2/\rho = 2/3$, we obtain
\begin{equation}
	\int f_{i,\pm}(\br)\rmd\br = 1.
\end{equation}
Then each $f_{i,\pm}$ is a one-electron density, and we can apply the one-electron bound to it,
\begin{equation}
	E_{\rm H}[f_{i,\pm}] \leq C_1 \int f_{i,\pm}^{4/3}(\br)\rmd\br.
\label{eq:f_onebody_bound}
\end{equation}

Now we shall express $E_{\rm x}$ in terms of $f_{\rm i,\pm}$. Writing
\begin{equation}
	h_i=\dfrac{g_i^2}{\rho}-\dfrac{\rho}{3},
\label{eq:two_remainder_densities}
\end{equation}
then $\sum_{i=1}h_i=0$ and $f_{i,\pm}=\rho/2+3h_i/4\pm\sqrt{3}g_i/2$. Then expanding $E_{\rm H}[f_{\rm i,\pm}]$ gives
\begin{equation}
	\begin{aligned}
		\sum_{i,\pm} E_{\rm H}[f_{\rm i,\pm}]
		=
		\dfrac{3}{2} E_{\rm H}[\rho]
		+
		\dfrac{3}{2} \sum_{i}E_{\rm H}[g_i]
		+
		\dfrac{9}{8} \sum_{i}E_{\rm H}[h_i],
	\end{aligned}
\end{equation}
with detailed derivation shown in the Supplemental Material \cite{SupplementalMaterial}. Using Eq.\eqref{eq:two_energy_components}, which also holds after replacing $d_i$ with $g_i$, we obtain
\begin{equation}
\begin{aligned}
	E_{\rm x}[\Phi]
	&=
	-\dfrac{1}{3}\sum_{i,\pm}E_{\rm H}[f_{i,\pm}]
	+\dfrac{3}{8}\sum_iE_{\rm H}[h_i] \\
	&\geq
	-\dfrac{1}{3}\sum_{i,\pm}E_{\rm H}[f_{i,\pm}] \\
	&\geq
	- C_1 \int \dfrac{1}{3}\sum_{i,\pm} f_{i,\pm}^{4/3}(\br)\rmd\br,
\end{aligned}
\label{eq:two_exact_energy}
\end{equation}
where we used Eq.\eqref{eq:f_onebody_bound} and the fact that $E_{\rm H}$ is nonnegative even for signed charge distributions. 

The final step is the pointwise estimate
\begin{equation}
	\dfrac{1}{3}\sum_{i,\pm}f_{i,\pm}(\br)^{4/3}
	\leq\rho(\br)^{4/3}.
\label{eq:two_density_cost}
\end{equation}
It follows from $\sum_i(g_i/\rho)^2=1$ and the following inequality for three real numbers,
\begin{equation}
	\sum_{i} \big[(1+\sqrt{3}s_i)^{8/3} 
	+ (1-\sqrt{3}s_i)^{8/3}\big] 
	\leq 3\times 4^{4/3},
\end{equation}
under the constraint $s_1^2+s_2^2+s_3^2=1$. Proof of this inequality is provided in the Supplemental Material \cite{SupplementalMaterial}. Combining Eq.\eqref{eq:two_exact_energy} and Eq.\eqref{eq:two_density_cost} ends the proof.

\section{Conclusion}
\label{sec:conclusion}

To summarize, we tighten the Lieb-Oxford bound on exchange energy to
\begin{equation}
    E_{\rm x}[\rho]\geq-1.091840\int\rho^{4/3}(\br)\rmd\br.
\end{equation}
The resulting interval for the optimal constant is $C_1\leq C_*\leq C_1+\delta$ with $C_1\simeq1.091817$ and $\delta=2.3\times10^{-5}$.  We also prove that the optimal one-electron constant $C_1$ holds for every two-electron determinant, extending the known result for a doubly occupied spatial orbital to the spin-polarized case.

The equality $C_*=C_1$ for arbitrary electron numbers remains open. The nearly tight universal bound and the exact two-electron result provide strong support for this conjecture and a firmer mathematical foundation for its use in density functional approximations.

\section*{Acknowledgments}
The author acknowledges the high-performance computing (HPC) platform of Peking University for providing HPC resources.

\section*{Data Availability}

Data and code supporting the reported results are publicly available from \cite{Li2026ExchangeCode}.

\section*{Disclosure of AI Use}
Generative AI tools (OpenAI's ChatGPT 6-Astra and DeepSeek's DeepSeek-V4.1-Flash-1017) were used for this work. More specifically,
\begin{itemize}
	\item In proving the nearly tight bound for arbitrary densities, AI tools were used to write the code for optimization and verification. ChatGPT 6-Astra also helped to prove that $D=1$ can provide no improvement.
	\item The tight bound for the two-electron case was proved almost solely by ChatGPT 6-Astra. The author's role in this part was to check the correctness of the proof and rewrite the proof in an easy-to-understand form.
	\item In preparing the manuscript, the author wrote the original draft, and DeepSeek-V4.1-Flash-1017 was used to assist in polishing it. 
\end{itemize} 
The author has carefully checked the correctness of all results and takes full responsibility for all contents of this work.

\bibliographystyle{achemso}
\nocite{Wolfram2023Mathematica133}
\bibliography{ref}

\clearpage
\onecolumngrid
\raggedbottom
\setcounter{section}{0}
\setcounter{subsection}{0}
\setcounter{equation}{0}
\setcounter{figure}{0}
\setcounter{table}{0}
\renewcommand{\thesection}{S\Roman{section}}
\renewcommand{\theequation}{S\arabic{equation}}
\renewcommand{\thefigure}{S\arabic{figure}}
\renewcommand{\thetable}{S\Roman{table}}
\renewcommand{\theHsection}{supp.\arabic{section}}
\renewcommand{\theHsubsection}{\theHsection.\arabic{subsection}}
\renewcommand{\theHequation}{supp.\arabic{equation}}
\renewcommand{\theHfigure}{supp.\arabic{figure}}
\renewcommand{\theHtable}{supp.\arabic{table}}
\pdfbookmark[0]{Supplemental Material}{supplement_material}
\begin{center}
  {\large\bfseries Supplemental Material for\\[4pt]
  Nearly Tight Lieb--Oxford Bound on the Exchange Energy}
\end{center}
\input{supplement.tex}
\end{document}

%% file: supplement.tex
\makeatletter
\begin{center}\textbf{CONTENTS}\end{center}
\let\smContentsLine\contentsline
\let\contentsline\@gobblefour
\addtocontents{toc}{\protect\let\protect\contentsline\protect\smContentsLine}
\def\@dotsep{3}
\def\numberline#1{\makebox[\@tempdima][l]{#1.}}
\def\l@section#1#2{\addvspace{.4em}\@dottedtocline{1}{0em}{2.5em}{\bfseries#1}{\bfseries#2}}
\def\l@subsection#1#2{\@dottedtocline{2}{0em}{1.7em}{\hspace*{2.5em}#1}{#2}}
\@starttoc{toc}
\makeatother

\section{Nearly Tight Bound}
\label{sec:sm_nearly_sharp}

This section supplies the integration identities, positivity proof, and verification details used to obtain the nearly tight bound in the main text. We retain the notation of the main text throughout.

\subsection{Radial integration of the control function}
\label{subsec:sm_radial}

The radial reduction below follows the proof of Lewin, Lieb, and Seiringer.\cite{Lewin202292} Recall that
\begin{equation}
\begin{aligned}
	a_\lambda(\br,\br')&=\lambda\abs{\br-\br'}\rho^{1/3}(\br),\\
	b_\lambda(\br,\br')&=\lambda\abs{\br-\br'}\rho^{1/3}(\br').
\end{aligned}
\end{equation}
Then
\begin{equation}
\begin{aligned}
	&\dfrac{1}{2\lambda^6}\int\int
	\dfrac{f(a_\lambda)+f(b_\lambda)}{\abs{\br-\br'}^7}\rmd\br\rmd\br'
	=\dfrac{1}{\lambda^6}\int\rmd\br\int
	\dfrac{f\!\left(\lambda\abs{\br-\br'}\rho^{1/3}(\br)\right)}{\abs{\br-\br'}^7}\rmd\br'.
\end{aligned}
\end{equation}

For fixed $\br$, introduce spherical coordinates centered at $\br$:
\begin{equation}
	\br'=\br+R\bo{\omega},\qquad
	\rmd\br'=R^2\rmd R\rmd\bo{\omega},\qquad
	\int_{S^2}\rmd\bo{\omega}=4\pi.
\end{equation}
Here $R=\abs{\br-\br'}$ and $\bo{\omega}$ is a unit vector. Since $\rho(\br)$ is fixed during the $\br'$ integration, the integrand has no angular dependence. Thus
\begin{equation}
	\int\dfrac{f\!\left(\lambda\abs{\br-\br'}\rho^{1/3}(\br)\right)}{\abs{\br-\br'}^7}\rmd\br'
	=4\pi\int_0^{+\infty}f\!\left(\lambda R\rho^{1/3}(\br)\right)R^{-5}\rmd R.
\label{eq:sm_control_radial}
\end{equation}
The power $R^{-5}$ comes from the original factor $R^{-7}$ and the radial volume element $R^2\rmd R$.

At points where $\rho(\br)>0$, set $x=\lambda R\rho^{1/3}(\br)$. The radial measure then transforms as
\begin{equation}
\begin{aligned}
	R&=\dfrac{x}{\lambda\rho^{1/3}(\br)},\qquad
	\rmd R=\dfrac{\rmd x}{\lambda\rho^{1/3}(\br)}, \qquad
	R^{-5}\rmd R=\lambda^4\rho^{4/3}(\br)x^{-5}\rmd x.
\end{aligned}
\end{equation}
Substitution into Eq.\eqref{eq:sm_control_radial} gives
\begin{equation}
	\int\dfrac{f(a_\lambda)}{\abs{\br-\br'}^7}\rmd\br'
	=4\pi\lambda^4\rho^{4/3}(\br)\int_0^{+\infty}f(x)x^{-5}\rmd x.
\end{equation}
Then
\begin{equation}
\begin{aligned}
	&\dfrac{1}{2\lambda^6}\int\int
	\dfrac{f(a_\lambda)+f(b_\lambda)}{\abs{\br-\br'}^7}\rmd\br\rmd\br'
	=\dfrac{4\pi}{\lambda^2}
	\left[\int\rho^{4/3}(\br)\rmd\br\right]
	\left[\int_0^{+\infty}f(x)x^{-5}\rmd x\right]
	=\dfrac{J[f]}{\lambda^2}Q_\rho.
\end{aligned}
\label{eq:sm_control_integral}
\end{equation}

\subsection{Nonnegativity of the density-matrix-weighted correction}
\label{subsec:sm_positivity}

Recall that
\begin{equation}
	G(x,y)=\sum_{\ell=1}^{L}w_\ell\int_0^{+\infty}
	k\sin k\,\eta_{\ell,x}(k)\eta_{\ell,y}(k)\rmd k,
\label{eq:sm_G_definition}
\end{equation}
where $w_\ell\geq0$, the functions $\eta_{\ell,x}$ are real, and
\begin{equation}
	\eta_{\ell,tx}(tk)=t^{-1}\eta_{\ell,x}(k),\qquad t>0.
\label{eq:sm_eta_scaling}
\end{equation}
The factor $\sin k$ changes sign, so Eq.\eqref{eq:sm_G_definition} does not make $G$ pointwise nonnegative. The property needed for the exchange bound instead concerns its integral with $\abs{\gamma_1}^2/\abs{\br-\br'}$. We establish this property by rewriting that integral as a sum of squared moduli.

Write $s_\lambda(\br)=\lambda\rho^{1/3}(\br)$ and $R=\abs{\br-\br'}$. Then $a_\lambda=Rs_\lambda(\br)$ and $b_\lambda=Rs_\lambda(\br')$. We set $\eta_{\ell,s_\lambda(\br)}=0$ where $\rho(\br)=0$. In the integral defining $G(a_\lambda,b_\lambda)$, rescale the integration variable by $k\mapsto Rk$. Equation~\eqref{eq:sm_eta_scaling} gives
\begin{equation}
	\eta_{\ell,Rs_\lambda(\br)}(Rk)
	=R^{-1}\eta_{\ell,s_\lambda(\br)}(k),
\end{equation}
and the same relation holds at $\br'$. Keeping the factors of $R$ explicit, we find
\begin{equation}
\begin{aligned}
	\dfrac{G(a_\lambda,b_\lambda)}{R}
	&=\sum_\ell\dfrac{w_\ell}{R}\int_0^{+\infty}
	(Rk)\sin(Rk)\,R^{-2}
	\eta_{\ell,s_\lambda(\br)}(k)\eta_{\ell,s_\lambda(\br')}(k)\,R\rmd k\\
	&=\sum_\ell w_\ell\int_0^{+\infty}
	k^2\dfrac{\sin(kR)}{kR}
	\eta_{\ell,s_\lambda(\br)}(k)\eta_{\ell,s_\lambda(\br')}(k)\rmd k.
\end{aligned}
\label{eq:sm_scaled_kernel}
\end{equation}

Next, let $\bk=k\bo{\omega}$ and take the polar axis along $\br-\br'$. With $t$ the cosine of the polar angle,
\begin{equation}
\begin{aligned}
	\int_{S^2}\rme^{\rmi k\bo{\omega}\cdot(\br-\br')}\rmd\bo{\omega}
	&=2\pi\int_{-1}^{1}\rme^{\rmi kRt}\rmd t
	=4\pi\dfrac{\sin(kR)}{kR}.
\end{aligned}
\label{eq:sm_angular_identity}
\end{equation}
Combining Eqs.\eqref{eq:sm_scaled_kernel} and \eqref{eq:sm_angular_identity} with $\rmd\bk=k^2\rmd k\rmd\bo{\omega}$ gives the three-dimensional Fourier representation
\begin{equation}
\begin{aligned}
	\dfrac{G(a_\lambda,b_\lambda)}{R}
	&=\sum_\ell\dfrac{w_\ell}{4\pi}\int
	\eta_{\ell,s_\lambda(\br)}(\abs{\bk})
	\eta_{\ell,s_\lambda(\br')}(\abs{\bk})\rme^{\rmi\bk\cdot(\br-\br')}\rmd\bk.
\end{aligned}
\label{eq:sm_fourier_kernel}
\end{equation}
The factor $1/(4\pi)$ comes from the angular average.

For orthonormal occupied orbitals, expand the density-matrix factor as
\begin{equation}
\begin{aligned}
	\abs{\gamma_1(\br,\br')}^2
	&=\left[\sum_i\psi_i(\br)\psi_i^*(\br')\right]
	\left[\sum_j\psi_j^*(\br)\psi_j(\br')\right]
	=\sum_{i,j}\big[\psi_i(\br)\psi_j^*(\br)\big]
	\big[\psi_i^*(\br')\psi_j(\br')\big].
\end{aligned}
\label{eq:sm_orbital_expansion}
\end{equation}
At fixed $\ell$ and $\bk$, the two spatial integrations in the Fourier representation therefore factorize:
\begin{equation}
\begin{aligned}
	&\int\int\abs{\gamma_1(\br,\br')}^2
	\eta_{\ell,s_\lambda(\br)}(\abs{\bk})
	\eta_{\ell,s_\lambda(\br')}(\abs{\bk})
	\rme^{\rmi\bk\cdot(\br-\br')}\rmd\br\rmd\br'\\
	&\quad=\sum_{i,j}
	\left[\int\psi_i(\br)\psi_j^*(\br)
	\eta_{\ell,s_\lambda(\br)}(\abs{\bk})\rme^{\rmi\bk\cdot\br}\rmd\br\right]
	\times
	\left[\int\psi_i^*(\br')\psi_j(\br')
	\eta_{\ell,s_\lambda(\br')}(\abs{\bk})\rme^{-\rmi\bk\cdot\br'}\rmd\br'\right].
\end{aligned}
\end{equation}
Because $\eta$ is real, the second bracket is the complex conjugate of the first. Substitution into Eq.\eqref{eq:sm_fourier_kernel} now yields
\begin{equation}
\begin{aligned}
	&\int\int\dfrac{\abs{\gamma_1(\br,\br')}^2G(a_\lambda,b_\lambda)}{\abs{\br-\br'}}\rmd\br\rmd\br'
	=\sum_{\ell,i,j}\dfrac{w_\ell}{4\pi}\int
	\left|\int\psi_i(\br)\psi_j^*(\br)
	\eta_{\ell,s_\lambda(\br)}(\abs{\bk})
	\rme^{\rmi\bk\cdot\br}\rmd\br\right|^2\rmd\bk
	\geq0.
\end{aligned}
\label{eq:sm_positive_squares}
\end{equation}
Every term on the right is nonnegative, since $w_\ell\geq0$. This is the required positivity of the integrated correction. 

\subsection{Evaluation of \texorpdfstring{$G$}{G}}
\label{subsec:sm_evaluation}

For the functions $\phi_\ell$ used in the numerical search,
\begin{equation}
	\eta_{\ell,x}(k)=\dfrac{1}{x}\phi_\ell(k/x)
	=\rme^{-k/(\beta x)}\sum_{m=1}^{D}
	\dfrac{v_{\ell m}k^m}{\beta^{m+1}x^{m+1}}.
\end{equation}
Multiplying the expansions at $x$ and $y$ and summing over $\ell$ gives
\begin{equation}
	G(x,y)=\sum_{m,n=1}^{D}M_{mn}\Gamma_{mn}(x,y),\qquad
	M_{mn}=\sum_\ell w_\ell v_{\ell m}v_{\ell n}.
\end{equation}
With $p=m+n+2$ and $u=(x+y)/(\beta xy)>0$, the remaining scalar integral is
\begin{equation}
	\Gamma_{mn}(x,y)=\dfrac{1}{\beta^p x^{m+1}y^{n+1}}
	\int_0^{+\infty}k^{p-1}\rme^{-uk}\sin k\rmd k.
\label{eq:sm_Gamma_integral}
\end{equation}
For positive integer $p$, repeated integration by parts gives
\begin{equation}
	\int_0^{+\infty}k^{p-1}\rme^{-(u-\rmi)k}\rmd k
	=\dfrac{(p-1)!}{(u-\rmi)^p}.
\end{equation}
Taking the imaginary part therefore yields
\begin{equation}
	\int_0^{+\infty}k^{p-1}\rme^{-uk}\sin k\rmd k
	=(p-1)!{\rm Im}\big[(u-\rmi)^{-p}\big].
\end{equation}
Since $u^{-p}/(\beta^p x^{m+1}y^{n+1})=x^{n+1}y^{m+1}/(x+y)^p$, Eq.\eqref{eq:sm_Gamma_integral} becomes
\begin{equation}
\begin{aligned}
	\Gamma_{mn}(x,y)
	&=\dfrac{(p-1)!x^{n+1}y^{m+1}}{(x+y)^p}{\rm Im}\left[\left(1-\rmi\dfrac{\beta xy}{x+y}\right)^{-p}\right],
\end{aligned}
\end{equation}
which is the expression used in the main text.

\subsection{Relation to the previous Coulomb correction}

To recover the Coulomb correction of our previous work,\cite{Li2026Improvement} consider a radial charge distribution $\sigma$ with $\int \sigma=0$ and write its Fourier transform as
\begin{equation}
	\widehat\sigma(k)=\int\sigma(\br)\rme^{-\rmi k\bo{e}\cdot\br}\rmd\br.
\end{equation}
The Fourier representation of the Coulomb interaction gives, for $x,y>0$,
\begin{equation}
	\dfrac{B_\sigma(x,y)}{x^3y^3}
	=\dfrac{2}{\pi}\int_0^{+\infty}\dfrac{\sin k}{k}
	\widehat\sigma(k/x)\widehat\sigma(k/y)\rmd k.
\label{eq:sm_old_fourier}
\end{equation}
This is precisely the new correction with one function, weight one, and
\begin{equation}
	\eta_x(k)=\sqrt{\dfrac{2}{\pi}}\dfrac{\widehat\sigma(k/x)}{k},
	\qquad
	\phi(q)=\sqrt{\dfrac{2}{\pi}}\dfrac{\widehat\sigma(q)}{q}.
\end{equation}
In particular, $\eta_{tx}(tk)=t^{-1}\eta_x(k)$. The charge neutrality $\int \sigma=0$ gives $\widehat\sigma(0)=0$. 

For multiple corrections, put $G=\sum_\ell B_{\sigma_\ell}/(x^3y^3)$. The former control condition states
\begin{equation}
	x^3y^3\big[(1-x-y)_++G(x,y)\big]\leq f(x)+f(y).
\end{equation}
Since $1-x-y\leq(1-x-y)_+$ and $f\geq0$, it follows that
\begin{equation}
	x^3y^3[1-x-y+G(x,y)]_+\leq f(x)+f(y).
\end{equation}
Thus every former feasible control remains feasible in the new general construction. The finite exponential-polynomial basis used for the numerical search is a particular choice within this broader family.

\subsection{Computer-assisted verification using rational arithmetic}
\label{subsec:sm_verification}

Numerical optimization on a finite grid provides a candidate function $G$ and control function $f$, but a rigorous bound requires two further steps. First, rounding errors must be controlled in both the constraint checks and the evaluation of $J[f]$. Second, the control inequality must hold for all $x,y\geq0$, including points between grid nodes and outside the search interval. Following the verification strategy of our previous work,\cite{Li2026Improvement} we replace the numerical parameters by rational numbers, construct $f$ on the full domain, and verify the inequality using analytic bounds and rational arithmetic. We describe these steps below for the $D=512$, $\beta=6$ construction.

\paragraph*{Rational parameters and the control function.}
We first replace the optimized weights $w_\ell$ and coefficients $v_{\ell m}$ by rational numbers, retaining $w_\ell\geq0$. Forming $M_{mn}=\sum_\ell w_\ell v_{\ell m}v_{\ell n}$ from these factors preserves positive semidefiniteness exactly. 

For the numerical representation of the control function, we use
\begin{equation}
 g(x)=\dfrac{2f(x)}{x^6},\qquad
 J[f]=2\pi\int_0^{+\infty}xg(x)\rmd x.
\end{equation}
For $x,y>0$, nonnegativity of $f$ makes the control inequality equivalent to
\begin{equation}
 F(x,y):=\dfrac{x^3g(x)}{2y^3}+\dfrac{y^3g(y)}{2x^3}
 -1+x+y-G(x,y)\geq0.
\label{eq:sm_gap}
\end{equation}

We choose rational nodes $x_0<\cdots<x_n=L$ and interpolate $g$ linearly between its nonnegative nodal values. The final grid has $30860$ nodes, with $x_0=3.930384\times10^{-8}$ and $L=32768$. The nodes and the values of $g$ are stored as integer multiples of $10^{-14}$ and $10^{-34}$, respectively. After solving the linear program on the refined grid, we increase the nodal values where needed to allow for interpolation errors.

\paragraph*{Extension to the origin and infinity.}
We extend $f$ to $[0,\infty)$ so that the control inequality~\eqref{eq:gram_control} holds by construction whenever $x$ or $y$ lies outside $[x_0,L]$. Since the other variable is unrestricted, we seek a uniform bound $1+G(x,y)\leq M_0$. This bound determines the coefficient in our extension near the origin and allows us to set $f=0$ beyond $L\geq M_0$, where $1-x-y+G(x,y)\leq0$.

To derive this bound, we substitute $q=k/x$ to obtain
\begin{equation}
	\int_0^{+\infty}k\eta_{\ell,x}(k)^2\rmd k
	=\int_0^{+\infty}q\phi_\ell(q)^2\rmd q,
\end{equation}
independently of $x>0$. Using $\abs{\sin k}\leq1$ followed by Cauchy--Schwarz, we obtain
\begin{equation}
\begin{aligned}
	\abs{G(x,y)}
	&\leq\sum_\ell w_\ell\int_0^{+\infty}k\abs{\eta_{\ell,x}(k)\eta_{\ell,y}(k)}\rmd k\\
	&\leq\sum_\ell w_\ell
	\left[\int_0^{+\infty}k\eta_{\ell,x}(k)^2\rmd k\right]^{1/2}
	\left[\int_0^{+\infty}k\eta_{\ell,y}(k)^2\rmd k\right]^{1/2}\\
	&=\sum_\ell w_\ell\int_0^{+\infty}q\phi_\ell(q)^2\rmd q
	=:M_0-1.
\end{aligned}
\label{eq:sm_uniform_G}
\end{equation}
For the chosen functions $\phi_\ell$, the integrals in this bound can be evaluated explicitly:
\begin{equation}
\begin{aligned}
	\int_0^{+\infty}q\phi_\ell(q)^2\rmd q
	&=\sum_{m,n=1}^{D}\dfrac{v_{\ell m}v_{\ell n}}{\beta^{m+n+2}}
	\int_0^{+\infty}q^{m+n+1}\rme^{-2q/\beta}\rmd q\\
	&=\sum_{m,n=1}^{D}v_{\ell m}v_{\ell n}
	\dfrac{(m+n+1)!}{2^{m+n+2}}.
\end{aligned}
\end{equation}
The powers of $\beta$ cancel. In particular, $M_0$ is rational when the weights $w_\ell$ and coefficients $v_{\ell m}$ are rational.

Equation~\eqref{eq:sm_uniform_G} therefore gives
\begin{equation}
 1-x-y+G(x,y)\leq M_0-x-y.
\end{equation}
We require $L\geq M_0$ and $x_i^3g(x_i)\geq2M_0x_0^3$ at every node. Since $g$ is linear and nonnegative on each interval, the minimum of $x^3g(x)$ on that interval occurs at an endpoint, so
\begin{equation}
 x^3g(x)\geq2M_0x_0^3\qquad(x_0\leq x\leq L).
\end{equation}
With $f(x)=x^6g(x)/2$ on $[x_0,L]$, we extend $f$ by
\begin{equation}
 f(x)=\dfrac{M_0}{2}x^6\quad(0\leq x<x_0),
 \qquad f(x)=0\quad(x>L).
\end{equation}
If $0<x,y<x_0$, then
\begin{equation}
 \dfrac{f(x)+f(y)}{x^3y^3}
 =\dfrac{M_0}{2}\left[\left(\dfrac{x}{y}\right)^3+
 \left(\dfrac{y}{x}\right)^3\right]\geq M_0.
\end{equation}
If $0<x<x_0\leq y\leq L$, the term $y^3g(y)/(2x^3)$ alone is at least $M_0$. If either variable exceeds $L$, then $1-x-y+G(x,y)\leq0$. Symmetry covers the remaining cases, and the original control inequality holds on the axes with $f(0)=0$ and the continuous extension $G(0,y)=G(x,0)=0$. Thus only $[x_0,L]^2$ remains to be checked.

\paragraph*{Verification between grid nodes.}
Although $g$ is linear between adjacent nodes, $F$ can attain its minimum inside a grid cell. On each rectangle, write $x=x_c+h_xt_1$ and $y=y_c+h_yt_2$, where $(x_c,y_c)$ is the center and $h_x,h_y$ are the half-widths. We approximate $F$ by a plane with value $v$ at the center and slopes $\alpha$ and $\gamma$ with respect to $t_1$ and $t_2$, respectively. Let $e\geq0$ bound how far the plane can lie above $F$ anywhere in the rectangle. For $|t_1|,|t_2|\leq1$ we obtain
\begin{equation}
 F(x,y)\geq v+\alpha t_1+\gamma t_2-e
 \geq v-|\alpha|-|\gamma|-e.
 \label{eq:sm_rectangle_bound}
\end{equation}
The plane attains its minimum at a corner. If this minimum is at least $e$, then $F\geq0$ throughout the rectangle. Otherwise, we subdivide it and repeat the test.

At each step we keep the constant and linear terms and bound the rest directly. For example, the only nonlinear term in $xy$ is $h_xh_yt_1t_2$, whose magnitude is at most $h_xh_y$. We combine the linear terms in Eq.~\eqref{eq:sm_gap} before taking absolute values so that the contributions from $g$ and $G$ can cancel.

The main difficulty is evaluating $G$ accurately. At large $D$, the terms in Eq.~\eqref{eq:gram_G_matrix_form} can be much larger than their sum, so even small relative errors can obscure the sign of $F$. We therefore use exact rational arithmetic to compute the coefficients $C_{jk}$ in the finite expansion
\begin{equation}
 G(x,y)=\sum_{j=0}^{D+1}\,\sum_{k=1}^{2D+2}C_{jk}T_j(a)\sin(k\theta),\qquad
 a=1-\frac{8xy}{(x+y)^2},\qquad
 \theta=2\arctan\frac{\beta xy}{x+y}.
 \label{eq:sm_cheb}
\end{equation}
Here $T_j$ is the degree-$j$ Chebyshev polynomial of the first kind. Since $a\in[-1,1]$, both factors multiplying $C_{jk}$ have magnitude at most one. Thus rounding a single $C_{jk}$ changes $G$ by at most the rounding error.

For efficient evaluation, we factor out $\sin\theta$ and approximate the remaining polynomial in $a$ and $\cos\theta$ locally by Taylor polynomials. We use Cauchy's estimate to bound the omitted terms over the full range of both arguments on the rectangle. We include this bound and all rounding errors in $e$. Together with Eq.~\eqref{eq:sm_uniform_G} and symmetry under $x\leftrightarrow y$, this verifies $F\geq0$ on $[x_0,L]^2$.

\paragraph*{Evaluation of the final bound.}
Since $g$ is linear on each interval $[a,b]$, its contribution to the objective is explicit:
\begin{equation}
 \int_a^b xg(x)\rmd x
 =\dfrac{b-a}{6}\big[(2a+b)g(a)+(a+2b)g(b)\big].
\end{equation}
Including the extension to the origin gives
\begin{equation}
 J[f]=\pi M_0x_0^2+2\pi\sum_{[a,b]}\int_a^b xg(x)\rmd x.
\end{equation}
The expression multiplying $\pi$ is rational. The final rational comparison gives
\begin{equation}
 \dfrac{27}{4}J[f]
 \leq(1.091839180624)^3.
\end{equation}
Together with the full-domain control inequality, this establishes $C_*\leq1.091840<C_1+\delta$ for $\delta=2.3\times10^{-5}$.

\subsection{Why the first basis function does not improve the bound}
\label{subsec:sm_D1}

Fix $D=1$ and $M_{11}>0$. Let $f$ satisfy Eq.~\eqref{eq:gram_control} with $J[f]<\infty$. We construct a control $f_0$ for $G=0$ with $J[f_0]<J[f]$. Once $f_0\geq0$, it suffices to check Eq.~\eqref{eq:control_inequality_lls} for $0<x\leq y$ and $x+y<1$.

We may assume $\beta\geq4$. Indeed, for $\beta\leq4$ we have $z=\beta xy/(x+y)\leq x+y<1$. At fixed $\beta M_{11}$, Eq.~\eqref{eq:gram_coefficient_Gamma} gives $G\propto(1-z^2)/(1+z^2)^4$, so increasing $\beta$ to $4$ only weakens Eq.~\eqref{eq:gram_control} on this region.

Set $a=2/\beta$, $A=24M_{11}/\beta^5$, $s=a/x$ and $t=a/y$. Equation~\eqref{eq:gram_coefficient_Gamma} gives
\begin{equation}
 x^3y^3G(x,y)=A(x+y)P\big((s+t)^2/4\big),\qquad
 P(u)=\frac{u-1}{(1+u)^4},\qquad b=\max_{u\geq0}P(u)=\frac{27}{2048}.
 \label{eq:D1_no_improvement}
\end{equation}
To obtain $f_0$, subtract $x^6G(x,x)/2=AxP(s^2)$ from $f(x)$ on $(0,1]$ and add back $2Abx$ on $(r,1]$, where $r=3/8$. Thus $f_0\geq f$ for $x>r$, while the diagonal constraint gives $2f_0(x)\geq x^6(1-2x)$ for $0<x\leq r$. In particular, $f_0\geq0$.

For $y\leq r$, the diagonal bounds suffice. Since $p(x)=x^3(1-2x)$ increases on $[0,r]$,
\begin{equation}
 2[f_0(x)+f_0(y)]\geq x^3p(x)+y^3p(y)\geq x^3p(y)+y^3p(x)=2x^3y^3(1-x-y).
\end{equation}
For $y>r$, set $Q(u)=P(\min\{u,5/3\})$. Since $P'(u)=(5-3u)/(1+u)^5$, $Q$ is nondecreasing and concave, with $P\leq Q\leq P+b$. Applying Jensen's inequality and using $(xs^2+yt^2)/(x+y)=st\leq(s+t)^2/4$ gives
\begin{equation}
 xP(s^2)+yP(t^2)\leq(x+y)Q(st)\leq(x+y)\big[P\big((s+t)^2/4\big)+b\big].
 \label{eq:sm_D1_pair}
\end{equation}
Since $2Aby\geq Ab(x+y)$, we have subtracted at most $x^3y^3G(x,y)$ from $f(x)+f(y)$. Thus Eq.~\eqref{eq:control_inequality_lls} holds in both cases.

Finally, direct integration and $a\leq1/2$ give
\begin{equation}
 \frac{J[f]-J[f_0]}{4\pi A}
 =\left[\frac{x^3}{3(a^2+x^2)^3}\right]_0^1-2b\int_r^1 x^{-4}\rmd x
 >\frac{64}{375}-\frac16>0.
\end{equation}
The decrease is independent of $f$, so $M_{11}=0$ is uniquely optimal for every $\beta>0$.

\section{Tight Bound for the Two-electron Case}
\label{sec:sm_two_electron}

\subsection{Expansion of the auxiliary Hartree energies}
\label{subsec:sm_two_energy}

The transformed $g_i$'s, chosen using Fillmore's theorem as explained in the main text, satisfy
\begin{equation}
 \sum_{i=1}^3g_i^2=\rho^2,\qquad
 \int g_i=0,\qquad
 \int\dfrac{g_i^2}{\rho}=\dfrac23,
 \qquad \int\rho=2.
\end{equation}
All quotients involving $\rho$ can be set to zero where $\rho=0$. Recall our definition in the main text,
\begin{equation}
 f_{i,\pm}=\dfrac{\rho}{4}
 \left(1\pm\sqrt3\dfrac{g_i}{\rho}\right)^2,
 \qquad 
 h_i=\dfrac{g_i^2}{\rho}-\dfrac{\rho}{3}.
\label{eq:sm_two_auxiliary}
\end{equation}
They obey $\int f_{i,\pm}=1$, $\int h_i=0$, and $\sum_i h_i=0$ pointwise. In particular,
\begin{equation}
 f_{i,\pm}=\dfrac{\rho}{2}+\dfrac{3h_i}{4}
                  \pm\dfrac{\sqrt3g_i}{2}.
\label{eq:sm_two_auxiliary_expansion}
\end{equation}

To keep track of the cross terms, define the symmetric Coulomb bilinear form
\begin{equation}
 D[u,v]=\int\int\dfrac{u(\br)v(\br')}{\abs{\br-\br'}}
       \rmd\br\rmd\br',\qquad E_{\rm H}[u]=\dfrac12D[u,u].
\end{equation}
For any coefficients $a,b$, the bilinearity gives
\begin{equation}
 E_{\rm H}[au+bv]
 =a^2E_{\rm H}[u]+b^2E_{\rm H}[v]+abD[u,v].
\end{equation}
Then
\begin{equation}
\begin{aligned}
 E_{\rm H}[f_{i,+}]+E_{\rm H}[f_{i,-}]
 &=2E_{\rm H}\!\left[\dfrac{\rho}{2}+\dfrac{3h_i}{4}\right]
   +2E_{\rm H}\!\left[\dfrac{\sqrt3g_i}{2}\right]
   +D\left[\dfrac{\rho}{2}+\dfrac{3h_i}{4},\dfrac{\sqrt3g_i}{2}\right]
   -D\left[\dfrac{\rho}{2}+\dfrac{3h_i}{4},\dfrac{\sqrt3g_i}{2}\right]\\
 &=2E_{\rm H}\!\left[\dfrac{\rho}{2}+\dfrac{3h_i}{4}\right]
 	+2E_{\rm H}\!\left[\dfrac{\sqrt3g_i}{2}\right] \\
 &=\dfrac12E_{\rm H}[\rho]+\dfrac32E_{\rm H}[g_i]
   +\dfrac98E_{\rm H}[h_i]+\dfrac34D[\rho,h_i].
\end{aligned}
\end{equation}
The remaining cross terms cancel after summation over $i$, since
$\sum_iD[\rho,h_i]=D[\rho,\sum_i h_i]=0$. Hence
\begin{equation}
 \sum_{i,\pm}E_{\rm H}[f_{i,\pm}]
 =\dfrac32E_{\rm H}[\rho]+\dfrac32\sum_iE_{\rm H}[g_i]
  +\dfrac98\sum_iE_{\rm H}[h_i].
\label{eq:sm_two_Hartree_sum}
\end{equation}
Using the exchange decomposition
$E_{\rm x}[\Phi]=-\tfrac12(E_{\rm H}[\rho]+\sum_iE_{\rm H}[g_i])$
then yields
\begin{equation}
 E_{\rm x}[\Phi]
 =-\dfrac13\sum_{i,\pm}E_{\rm H}[f_{i,\pm}]
   +\dfrac38\sum_iE_{\rm H}[h_i]
 \geq-\dfrac13\sum_{i,\pm}E_{\rm H}[f_{i,\pm}].
\label{eq:sm_two_exact_energy}
\end{equation}

\subsection{The scalar inequality for six auxiliary densities}
\label{subsec:sm_scalar}

For the auxiliary densities, we take $s_i=g_i/\rho$ wherever $\rho>0$. We show that, for $s_1^2+s_2^2+s_3^2=1$,
\begin{equation}
 F(s_1,s_2,s_3)=\sum_{i=1}^3\Big(\abs{1+\sqrt3s_i}^{8/3}+\abs{1-\sqrt3s_i}^{8/3}\Big)
 \leq3\times4^{4/3},
\label{eq:sm_scalar}
\end{equation}
with equality attained at $s_1=s_2=s_3=1/\sqrt3$.

\begin{figure}[htbp]
 \centering
 \includegraphics[width=0.66\textwidth]{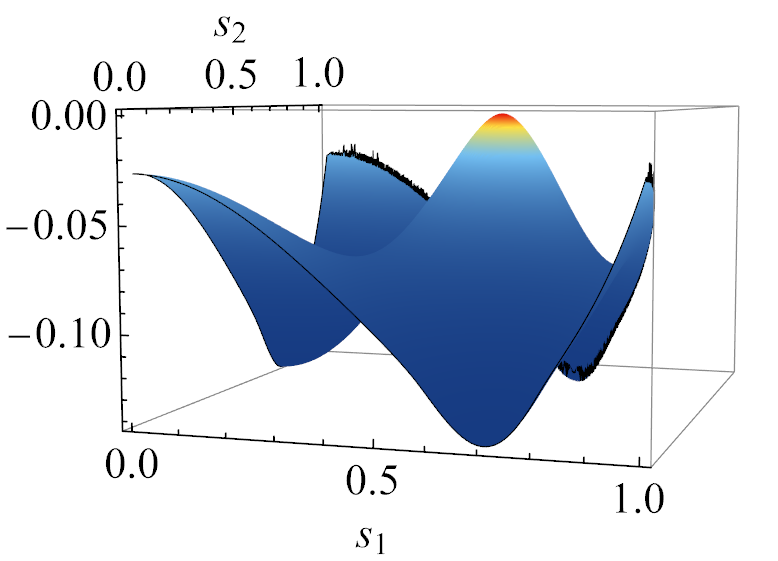}
 \caption{Visualization of the scalar inequality in Eq.\eqref{eq:sm_scalar}. The function $F(s_1,s_2,s_3)-3\times4^{4/3}$ is plotted with $s_3=\sqrt{1-s_1^2-s_2^2}$. Its maximum is zero at $s_1=s_2=s_3=1/\sqrt3$. This figure is plotted using Mathematica 13.3.\cite{Wolfram2023Mathematica133}}
 \label{fig:sm_scalar_surface}
\end{figure}

First, $F$ is even in each $s_i$, so it suffices to consider $s_i\geq0$. Figure~\ref{fig:sm_scalar_surface} illustrates Eq.\eqref{eq:sm_scalar} by plotting $F(s_1,s_2,\sqrt{1-s_1^2-s_2^2})-3\times4^{4/3}$ over the quarter disk $s_1^2+s_2^2\leq1$, $s_1,s_2\geq0$. Red highlights the region near the maximum. The plotted difference is nonpositive and attains its maximum of zero at $s_1=s_2=1/\sqrt3$.

Now set $t_i=3s_i^2$ and $H(t)=(1+\sqrt t)^{8/3}+\abs{1-\sqrt t}^{8/3}$. Then $t_i\geq0$, $\sum_i t_i=3$, and $F(s_1,s_2,s_3)=\sum_iH(t_i)$. Since $H$ is differentiable for $t\geq0$, any interior extremum under this constraint must satisfy
\begin{equation}
 H'(t_1)=H'(t_2)=H'(t_3).
\label{eq:inner_stationary_condition}
\end{equation}
This follows from the stationarity conditions for the Lagrangian with multiplier $\lambda$,
\begin{equation}
 \partial_{t_i}\mathcal{L}=0,\qquad
 \mathcal{L}=\sum_{i=1}^{3}H(t_i)-\lambda(t_1+t_2+t_3-3).
\end{equation}
Direct differentiation gives $H''(t)<0$ for $t<5/4$ and $H''(t)>0$ for $t>5/4$, so $H'$ first decreases and then increases. Consequently, the three $t_i$'s satisfying Eq.\eqref{eq:inner_stationary_condition} can take at most two distinct values. By permutation symmetry, we may assume $t_2=t_3$. The search for an interior maximum therefore reduces to the one-dimensional line $(3-2t,t,t)$ with $0\leq t\leq3/2$.

Any remaining global maximum must lie on the boundary. Again by permutation symmetry, we may assume $t_1=0$ and search along the line $(0,t,3-t)$ with $0\leq t\leq3$.

These two one-dimensional maximizations involve elementary but lengthy calculus. The maximum along the first line is
\begin{equation}
 3\times H(1)=3\times4^{4/3}\simeq19.04881262,
\end{equation}
attained at $(1,1,1)$. The maximum along the boundary is
\begin{equation}
 H(3)+4=(\sqrt3+1)^{8/3}+(\sqrt3-1)^{8/3}+4\simeq19.02242476,
\end{equation}
attained at $(0,0,3)$ and $(0,3,0)$, and at $(3,0,0)$ by permutation symmetry. Comparing the two values establishes $3\times4^{4/3}$ as the global maximum.